\pdfoutput=1
\documentclass[10pt,conference]{IEEEtran}

\usepackage[T1]{fontenc}
\usepackage{cite}
\usepackage{booktabs}
\usepackage{graphicx}
\usepackage{multirow}
\usepackage{xcolor}
\usepackage{url}

\usepackage{capt-of}

\usepackage[most]{tcolorbox}
\definecolor{reportbg}{HTML}{F5F7FA}
\definecolor{reportborder}{HTML}{CBD2DA}
\definecolor{anchorblue}{HTML}{245A81}

\renewcommand{\IEEEtitletopspace}{0pt}
\makeatletter
\def\@IEEENORMtitlevspace{0.5\baselineskip}
\def\@IEEEMINtitlevspace{0.25\baselineskip}
\makeatother

\title{An Empirical Study of Vulnerability Localization with Third-Party Reports}

\author{
\IEEEauthorblockN{Mingsheng Cai\textsuperscript{1}, Joanna Cecilia da Silva Santos\textsuperscript{2}, Adriana Sejfia\textsuperscript{1}}
\IEEEauthorblockA{\textsuperscript{1}University of Edinburgh\qquad
\textsuperscript{2}University of Notre Dame\\
\{mingsheng.cai, asejfia\}@ed.ac.uk, joannacss@nd.edu}
}

\begin{document}

\maketitle

\begin{abstract}
Third-party vulnerability reports are indispensable to software security maintenance, yet they describe how a vulnerability manifests rather than where it resides in code.
Software engineers take 24 days to 9 months to localize and fix a reported vulnerability, leaving systems exploitable in the meantime.
Automating this process is therefore critical. A natural starting point towards automation is records of past vulnerabilities.
However, their value for automated localization has yet to be investigated.
In this research, we conduct a large-scale empirical study using \emph{PrismVul}, a benchmark of 6,851 vulnerability entries from 831 Open-Source Software (OSS) projects spanning 11 programming languages.
Each benchmark entry links a third-party report to the corresponding vulnerable code.
We evaluate four technique families: statistical methods, machine learning, code retrieval, and LLM agents, alongside general bug localization methods.
Our results indicate that automated vulnerability localization is non-trivial, as most vulnerabilities occur at unique locations.
Consequently, methods confined to historically observed locations provide limited coverage, whereas comprehensive techniques that look beyond just the location are more promising.
With historical third-party reports, LLM agents perform best and outperform the evaluated general bug localization methods, achieving up to 86.09\% Recall@5 and reaching 81.76\% on previously unseen OSS projects.
To account for cases when such reports may be scarce, we consider summary descriptions from public vulnerability databases (e.g., NVD) and establish that they can safely substitute third-party reports in agent-based localization.
Our findings establish realistic baselines for automated vulnerability localization and demonstrate the value of historical third-party reports.

\end{abstract}


\section{Introduction}
\label{sec:introduction}

\begin{figure}[t]
    \centering
    \includegraphics[width=1.0\linewidth]{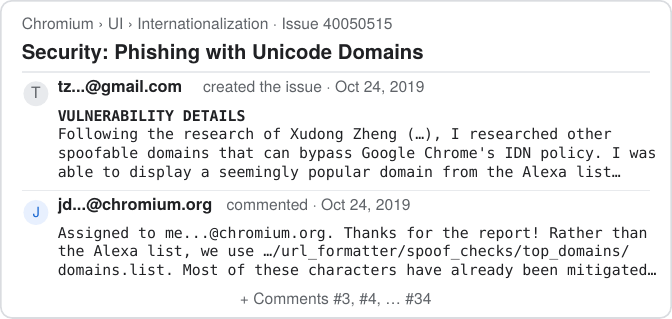}
     \vspace{-15pt}
    \caption{A third-party report from the Chromium Issue Tracker describing a phishing vulnerability involving Unicode domains.}
    \label{fig:chromium-vuln-report}
    \vspace{-20pt}
\end{figure}

Security is a crucial cross-cutting concern in software development. Functionalities such as authentication, authorization, and input validation protect software systems and their users. Mistakes in designing or implementing them lead to vulnerabilities.
Many vulnerabilities are discovered by third parties~\cite{alexopoulos2021vulnerability}, such as bug hunters and end users, who submit reports describing the observed behavior, triggering conditions, and potential impact of their findings, as shown in Figure~\ref{fig:chromium-vuln-report}.
Third-party reports, therefore, play an important role in maintaining software security~\cite{finifter2013empirical, walshe2020empirical}.

However, reporters are not necessarily familiar with the implementation and rarely identify precisely the vulnerable code~\cite{ayala2025deep}.
Software developers must therefore map the report's natural-language evidence to relevant code locations before they can move to fixing the vulnerability.
Figure~\ref{fig:chromium-vuln-report} illustrates this gap. The report explains that an attacker can craft a URL such as \texttt{wiki\th{}edia.org} that visually resembles \texttt{wikipedia.org}, but it does not identify the responsible code.
Localizing the vulnerability requires tracing this behavior to \path{components/url_formatter/spoof_checks/idn_spoof_checker.cc} within a roughly 35-MLOC codebase.
Many vulnerabilities span multiple code locations~\cite{sejfia2023toward}, further complicating localization.
Studies report that remediation can take from 24~days to 9~months after disclosure, during which the vulnerability remains exploitable~\cite{arora2006empirical, veracode2025state}.
This motivates the central question of our study: given a third-party vulnerability report, can we identify where the vulnerability is located?

A large body of publicly available historical vulnerability records offers a potential source of evidence for answering this question~\cite{fan2020ac, chen2023diversevul, ni2024megavul, ding2024vulnerability}.
Public vulnerability databases, such as the National Vulnerability Database (NVD), aggregate Common Vulnerabilities and Exposures (CVE) records, including vulnerability descriptions and security metadata. Open-source software (OSS) projects also publish security advisories, patches for previously disclosed vulnerabilities, and engineering discussions preceding those patches.
These historical records have been widely used to study and detect vulnerabilities~\cite{chakraborty2021deep, fu2022linevul, li2018vuldeepecker, cheng2021deepwukong}, but so far they have not been used to automate vulnerability localization.
While general bug localization has been extensively explored, in these studies vulnerabilities are often considered either out of scope or grouped together with general bugs~\cite{wong2016survey, kang2024quantitative, li2019deepfl, li2016iterative, saha2013improving, sun2019bug, zhou2012should, niu2025deep}. However, vulnerabilities have been shown to exhibit characteristics distinct from general bugs~\cite{li2017large, grottke2005classification}, and therefore merit more dedicated attention given their severe impact.
Together, these gaps leave open how historical vulnerability data can inform the localization of newly reported vulnerabilities.

Investigating this question at scale poses three data challenges.
First, third-party reports are scattered across platforms, and many projects have few or no past reports publicly available.
Second, the ensuing engineering discussions following a third-party vulnerability report might include both irrelevant content and precise vulnerable code locations. A dataset to learn from and establish accuracy levels for vulnerability localization that contains irrelevant content or the actual vulnerability locations is biased and cannot be reliably used in our task. Therefore, removing this part of the historical reports is an open challenge.
Third, patches often modify vulnerable code alongside other changes needed to complete the fix and unrelated refactoring. Not every modified code location should therefore be treated as vulnerable.

To address these challenges, we construct \textbf{\emph{PrismVul}} by linking curated third-party reports to vulnerable repository revisions and localization targets. In addition, to address the first challenge, i.e., the lack of third-party reports, \emph{PrismVul} also provides \emph{post-fix summaries}. After a vulnerability is fixed, OSS projects usually make it publicly available and add it to datasets such as the NVD, providing a description of the vulnerability. These descriptions may contain explicit code-location cues, so to reliably use them as a learning source we scrub all such cues as described in \S~\ref{sec:benchmark:report} and only utilize the resulting succinct summary in our study. Similarly, to address the second challenge, we curate historical reports and remove both irrelevant content and precise vulnerability locations from them. Finally, we address the third challenge by leveraging an LLM agent to determine solely the vulnerable code locations from the modified code.
The final benchmark comprises 6,851 vulnerability entries from 831 OSS projects spanning 11 programming languages.
Each entry links a third-party report with the corresponding vulnerable code locations as targets. When available, the entries also contain post-fix summaries and other metadata.

On this benchmark, we evaluate four technique families: statistical methods, Machine Learning (ML) models, Code Information Retrieval (CoIR), and agents powered by Large Language Models (LLMs).
Statistical and ML methods use project histories to predict vulnerable code \cite{neuhaus2007predicting, scandariato2014predicting, perl2015vccfinder}; a limitation of these approaches is that they can do so solely based on previously seen vulnerable locations.
CoIR instead retrieves code snippets from the target repository by their relevance to the report, while LLM agents interactively search and inspect the repository~\cite{wu2024effective, xi2025trace}.
We additionally evaluate Agentless~\cite{xia2024agentless} and CoSIL~\cite{jiang2025cosil}, two general bug localization methods, to assess whether techniques developed for general software issues can localize vulnerabilities.
We evaluate these techniques in two project settings: within-project and cross-project.
The within-project setting targets projects with sufficient histories: earlier third-party reports from the same project serve as historical references. In this setting, we also simulate cases where third-party reports may be absent and substitute them with post-fix summaries.
The cross-project setting, on the other hand, targets projects with limited histories. In this case, the historical data can only come from other projects, allowing us to assess generalization across projects.
This comparison establishes effectiveness baselines, highlights trade-offs in performance, repository interaction, and data dependence, and enables us to examine when and why localization succeeds or fails.

We organize the study around three research questions:

\noindent\textbf{RQ1: Effectiveness and generalization.}
This question establishes the performance levels of different technique families for localizing vulnerable code within and across projects using historical reports. Each technique uses historical reports in a manner appropriate to its design.

\noindent\textbf{RQ2: Ablation on historical report utility.}
From our technique families, the CoIR and the agentic techniques can be readily used without access to historical data. This question explores the degree to which historical third-party reports provide additional help for these select techniques. Additionally, we account for cases where historical reports may not be available but post-fix summaries of vulnerabilities are and ask whether these summaries can be reliably used to support vulnerability localization.

\noindent\textbf{RQ3: Localization challenges and mitigation.} Finally, we explore the factors associated with localization difficulty and ways to mitigate localization failures.

Three observations emerge from the research questions. First, CoIR and LLM agents outperform statistical and ML methods that rely on previously observed vulnerable code locations.
LLM agents perform best, reaching 86.09\% Recall@5 within projects and 81.76\% across projects.
The performances of Agentless and CoSIL are also below that of the LLM agent in both settings.
Second, historical third-party reports improve the performance of both CoIR and agents.
Similarly, using post-fix summaries as historical references instead of third-party reports largely preserves agent performance, reducing agent Recall@5 by at most 3.05~pp, but reduces fine-tuned CoIR Recall@5 by over 27~pp.
Third, localization remains challenging when vulnerabilities span multiple locations.
Performance declines substantially as vulnerable code becomes more dispersed.
These results point to opportunities to incorporate code structure into future localization methods.

To summarize, our contributions are the following:

\begin{itemize}

    \item \textbf{\emph{PrismVul}}, a benchmark of 6,851 vulnerability entries across 831 OSS projects and 11 programming languages. It links third-party reports to affected repository revisions and corresponding vulnerable code locations as well as post-fix summaries.

    \item A comparative evaluation of four technique families and two general bug localization methods in within-project and cross-project settings.

    \item An analysis of localization challenges, examining how performance varies with vulnerability and report characteristics and how localization gaps differ across techniques.

\end{itemize}

\section{Background}
\label{sec:background}

\subsection{Third-Party Reports and Post-Fix Summaries}
\label{sec:background:report}

The handling of a third-party reported vulnerability typically involves discovery, reporting, triage, and repair, alongside disclosure and public documentation.
During reporting, a bug hunter or end user files a report to the project's maintainers, describing the observed misbehavior and providing supporting evidence, such as crash logs and reproduction steps.
These reports are submitted through reporting platforms, including issue and bug trackers (e.g., Bugzilla) and vulnerability disclosure or bug bounty platforms (e.g., Huntr and HackerOne).
Project maintainers then assess the reported behavior, investigate possible root causes, and discuss it with the reporter as they develop and validate a fix.
Once maintainers confirm the vulnerability, an authorized CVE Numbering Authority (CNA) may assign it a Common Vulnerabilities and Exposures (CVE) identifier, a stable public reference for a specific vulnerability. The CVE Program coordinates this identification system, while MITRE maintains its infrastructure~\cite{cve_program}.
After a fix is released and the vulnerability is publicly disclosed, databases such as the National Vulnerability Database (NVD) and CVEDetails aggregate the corresponding CVE record and related metadata~\cite{nvd,cvedetails}.
This information includes a brief vulnerability description, Common Weakness Enumeration (CWE) categories describing the underlying weakness, and Common Platform Enumeration (CPE) identifiers that standardize affected product and version names.

Third-party reports form an important component of our study. Although formats vary across reporting platforms, a third-party report typically contains an initial description and may include an ensuing discussion in the form of chronological comments or updates, as can be seen in Figure~\ref{fig:chromium-vuln-report}.
The  discussion creates two concerns for localization evaluation. First, it mixes useful technical evidence with irrelevant content, such as automated bot messages, triager assignments, and bug-bounty correspondence. Second, later comments (once the maintainers have understood the vulnerability) may also reveal confirmed vulnerable locations or references to the fixing patches. This could potentially bias our dataset:
the irrelevant content introduces noise, whereas the location or patch details expose localization targets and may inflate the effectiveness of the techniques we study.
For our study, we therefore define a \textbf{\emph{third-party report}} as the initial description and useful technical comments available before the fix, after removing irrelevant content and explicit information that reveals the fix.
The procedure is detailed in \S~\ref{sec:benchmark:report}. We also provide additional experiments which consider solely the initial description.

\begin{figure}[h]
\vspace{-10pt}
\centering
\begin{tcolorbox}[
  enhanced,
  colback=reportbg,
  colframe=reportborder,
  boxrule=0.8pt,
  arc=3pt,
  left=8pt, right=8pt, top=3pt, bottom=3pt
]
\small\itshape
Google Chrome before {\color{anchorblue}\bfseries\texttt{50.0.2661.102}} on Android mishandles / (slash) and \textbackslash{} (backslash) characters, which allows attackers to conduct directory traversal attacks via a file: URL, related to {\color{anchorblue}\bfseries\texttt{net/base/escape.cc}} and {\color{anchorblue}\bfseries\texttt{net/base/}\allowbreak\texttt{filename\_util.cc}}.
\end{tcolorbox}
\vspace{-5pt}
\caption{An NVD description for \texttt{CVE-2016-1671}. {\color{anchorblue}\bfseries\texttt{Highlighted}} spans explicitly disclose the location associated with the vulnerability.}
\label{fig:anchor-leakage}
\vspace{-10pt}
\end{figure}

\begin{figure*}[!t]
    \centering
    \begin{minipage}[t]{0.64\textwidth}
        \vspace{0pt}
        \centering
        \includegraphics[width=\linewidth]{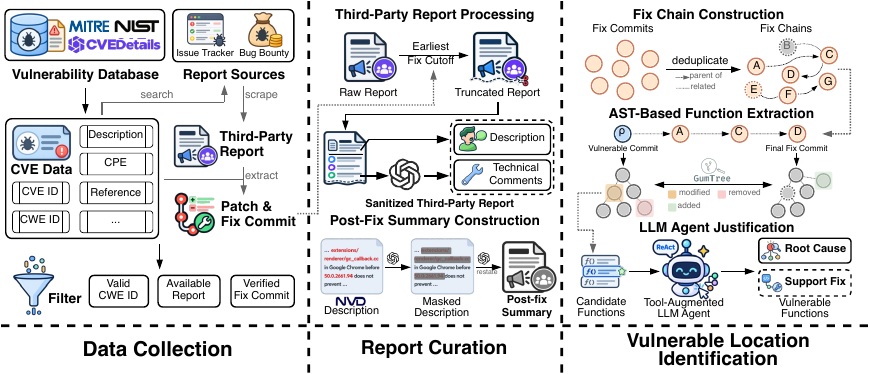}
        \vspace{-22pt}
        \captionof{figure}{Overview of the \emph{PrismVul} construction pipeline.}
        \label{fig:benchmark-pipeline}
    \end{minipage}\hfill
    \begin{minipage}[t]{0.36\textwidth}
        \vspace{0pt}
        \centering
        \includegraphics[width=\linewidth]{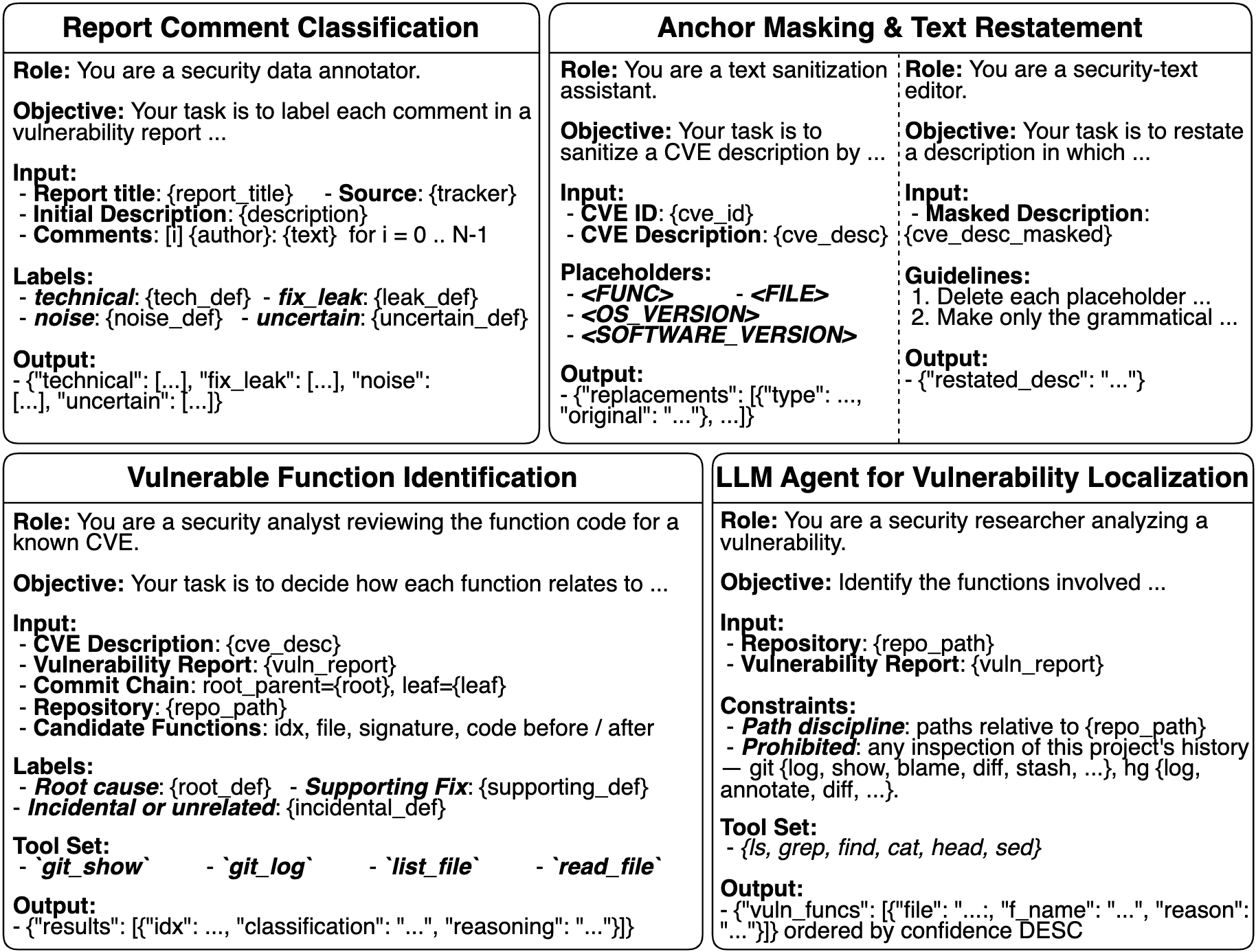}
        \vspace{-20pt}
        \captionof{figure}{Prompts for the four LLM-assisted tasks.}
        \label{fig:llm-prompts}
    \end{minipage}
    \vspace{-15pt}
\end{figure*}

Post-fix summaries are another important component of our study. NVD descriptions provide an alternative source of historical information in cases where third-party reports may not be available. These descriptions capture the vulnerability causes and potential impacts after investigation and repair~\cite{wu2024effective}.
They may therefore reference vulnerable  code locations, confirmed only after the vulnerability fix, as shown in Figure~\ref{fig:anchor-leakage} where vulnerable files are explicitly named.
As discussed above, precise localization information may lead to biased datasets and inflated performance metrics for our studied techniques.
We therefore remove these explicit location cues, which we call \emph{anchors}, from NVD descriptions to construct \textbf{\emph{post-fix summaries}} for use as alternative historical references in localization.
The location removal procedure is detailed in \S~\ref{sec:benchmark:report}.

\subsection{Related Vulnerability Analysis Tasks}
\label{sec:background:related}

Report-driven vulnerability localization differs from two related tasks.
\emph{Vulnerability detection} typically takes a code unit, such as a function or program slice, as input and predicts a binary verdict on whether it is vulnerable~\cite{chakraborty2021deep, li2018vuldeepecker, cheng2021deepwukong}.
In contrast, our task starts from a specific third-party report and identifies the code locations responsible for the reported vulnerability.
\emph{Security patch localization} uses information about a disclosed vulnerability to find its fix commits, rather than the vulnerable code locations in the affected repository~\cite{tan2021locating}.

\section{\emph{PrismVul} Construction}
\label{sec:benchmark}

Evaluating our vulnerability localization task requires a benchmark that connects each third-party report to the affected repository and reliable code location targets without exposing information that is realistically unavailable at reporting time. Satisfying these constraints, we construct \emph{PrismVul} through three stages described below. Figure~\ref{fig:benchmark-pipeline} summarizes this pipeline.

\subsection{Data Collection}
\label{sec:benchmark:collection}

Our study requires third-party reports as both localization inputs and historical references, NVD descriptions as  alternative historical data, and the actual vulnerable code locations.
Our data collection efforts therefore focused on providing all these necessary pieces of information.

We begin by searching vulnerability records in MITRE, NVD, and CVEDetails since their metadata provides structural vulnerability information, including a CVE ID, and external references may contain the original third-party reports.
After merging records by CVE ID, our snapshot dated 21 July 2026 contains 368,155 CVE records published between 1988 and 2026.
Since our study examines whether a project's historical vulnerability data supports localization of its newly reported vulnerabilities, we map each record to its affected OSS project using CPE vendor and product identifiers, supplemented by the CNA metadata.
We exclude records without a valid CWE category or a public source code repository, in an effort to curate a high-quality dataset.
These filters leave 28,965 vulnerability entries across 1,549 OSS projects.

We next associate each entry with the third-party report in which the vulnerability was first submitted, using the entry's external references as initial leads.
From an initial manual inspection, we identify recurring reporting-platform domains and URL structures and implement parsers for direct report links, such as \texttt{crbug.com/<id>} and \texttt{hackerone.com/reports/<id>}.
When no direct link is found, we search the affected project's reporting platform using the CVE ID and associated metadata.
We also mine report links in security advisories and repository records. This yields 13,044 reports found across 1,399 projects.
For each of these third-party reports, we obtain the description submitted when the report was opened, subsequent comments, and their timestamps for the curation in \S~\ref{sec:benchmark:report}.

Finally, to obtain the vulnerable code, we collect each vulnerability's fix commits either from NVD references, collected third-party reports, or repository history searches.
We verify that each collected commit belongs to the project's repository and that its commit metadata or linked review associates it with the vulnerability, excluding those that do not meet these criteria.
For the retained commits, we retrieve their metadata and code changes for vulnerable location identification in \S~\ref{sec:benchmark:identification}.
This stage yields 10,001 entries across 1,308 projects.

\subsection{Report Curation}
\label{sec:benchmark:report}

We next process the raw third-party reports and NVD descriptions into the sanitized third-party reports and post-fix summaries defined in \S~\ref{sec:background:report}.

\subsubsection{Third-Party Report Processing}
\label{sec:benchmark:report:thirdparty}

The collected raw third-party reports contain descriptions and, where available, subsequent comments, as shown in Figure~\ref{fig:chromium-vuln-report}.
These comments interleave technical evidence with irrelevant content, such as automated notifications and administrative exchanges, and sometimes disclose the eventual fix.
To build a reliable benchmark, we keep the report description and only technical comments posted before the fix.

Specifically, for each vulnerability, we retain only comments timestamped before the earliest identified fix commit to prevent potential leakage of information available only after the fix. This is not sufficient to remove the complete set of irrelevant content or even fix information.
That is why we use \texttt{GPT-5.6 Sol} to classify the remaining comments as \textbf{Technical} (reproduction or diagnostic evidence), \textbf{Fix leak} (fixes or confirmed vulnerable locations), \textbf{Noise} (non-technical content), or \textbf{Uncertain} (no confident assignment).
The LLM uses \texttt{xhigh} reasoning effort,
\texttt{temperature=1.0}, and \texttt{top\_p=0.98}.
The prompt we use is in Figure~\ref{fig:llm-prompts} following the LLM Guidelines for SE~\cite{baltes2025guidelines}. Through independent human validation, we confirm the LLM reaches an accuracy level of 93.30\%, as detailed in \S~\ref{sec:benchmark:validation}.
We keep only \textbf{Technical} comments alongside the description to form the sanitized third-party report.

\subsubsection{Post-Fix Summary Construction}
\label{sec:benchmark:report:surrogate}

NVD descriptions may disclose confirmed vulnerable code locations through \emph{anchors}, such as function names and file paths (Figure~\ref{fig:anchor-leakage}).
Using them directly as historical references would leak localization targets and bias our dataset.
We therefore use \texttt{GPT-5.6 Sol}, configured as in \S~\ref{sec:benchmark:report:thirdparty}, to construct post-fix summaries in two stages: \emph{anchor masking} and \emph{text restatement}.

\emph{Anchor masking} replaces function names, file paths, software versions, and operating system versions with placeholders.
\emph{Text restatement} then removes the placeholders and minimally repairs the surrounding text.
The prompt in Figure~\ref{fig:llm-prompts} instructs the LLM to preserve the root cause, triggering conditions, and consequences while omitting explicit code locations.
In a manual validation, anchor masking  achieves 96.92\% accuracy (details in \S~\ref{sec:benchmark:validation}).

\subsection{Vulnerable Location Identification}
\label{sec:benchmark:identification}

In our study, we represent each vulnerable code location enclosed in a \emph{function} or \emph{method} and derive a function-level ground truth from the collected fix commits in three steps: (1) fix chain construction, (2) changed function extraction, and (3) LLM-driven justification on the role of extracted functions in the vulnerability fix.
The following subsections detail these steps.

\subsubsection{Fix Chain Construction}
\label{sec:benchmark:identification:chain}

A single vulnerability may be fixed by more than one commit, and these fixes may also be cherry-picked to release branches.
Treating these copies independently would overrepresent the same vulnerability in the benchmark. Deduplicating identical function bodies can remove repeated code samples~\cite{fan2020ac, chen2023diversevul, ding2024vulnerability}, but does not address the cases where multiple commits jointly fix a vulnerability.
We represent such commit sequences as \emph{fix chains}, constructed by first removing duplicates and then linking the remaining commits through their parent--child relationships.

For each vulnerability $v$, let $\mathcal{S}_v$ denote its collected fix commits.
We first follow explicit cherry-pick markers to their source commits within $\mathcal{S}_v$ until no further source can be resolved.
Because markers may be absent or unresolved, we also normalize commit messages (e.g., we remove cherry-pick annotations, review metadata etc.) and consider commits with identical normalized messages as duplicates.
We denote the resulting deduplicated set by $\widetilde{\mathcal{S}}_v$.

Within $\widetilde{\mathcal{S}}_v$, we link commits through direct parent--child relationships to form fix chains; an unlinked commit forms a chain on its own. When a vulnerability has multiple independent fix chains, we consider all of them under the same vulnerability entry.
For each chain $(c_1, \ldots, c_k)$, the parent of $c_1$, denoted by $\rho$, represents the vulnerable revision, while $c_k$ represents the fixed revision. This process yields 9,979 entries across 1,293 OSS projects.

\subsubsection{Function Extraction}
\label{sec:benchmark:identification:extraction}

For each fix chain, we compare the code at revisions $\rho$ and $c_k$ to extract candidate functions.
Differencing these two endpoints captures cumulative changes that the chain made to resolve the vulnerability.

Naive text-based differencing is sensitive to changes that do not alter program semantics, such as whitespace and brace reformatting.
We therefore use GumTree~\cite{gumtreeRepo}, an Abstract Syntax Tree (AST) differencing tool, to compare source files and generate edit scripts over AST nodes.
Since the edit script aligns syntax nodes rather than line positions, the comparison ignores formatting and comment changes.

To obtain function-level changes, we inspect edit operations and trace each one upward to its enclosing function node.
Each recorded function is classified as \texttt{modified}, \texttt{removed}, or \texttt{added} according to its edit operations.
Following existing research~\cite{fan2020ac, ding2024vulnerability}, we treat \texttt{modified} and \texttt{removed} functions as the candidates for each fix chain.
Cases where the fixes affect only configuration or documentation files are excluded.
This leaves 7,488 entries across 875 OSS projects with non-empty candidate sets.
These candidates are further examined for their relevance to the vulnerability.

\subsubsection{LLM Agent Justification}
\label{sec:benchmark:identification:justification}

Besides changes made to the vulnerable functions, candidate functions may also include incidental changes, such as refactoring or unrelated interface adjustments~\cite{sejfia2021identifying}.
Assessing their relevance to the vulnerability requires relating the reports and commit messages to the changed code and its repository context, making manual review infeasible at this scale.
We therefore use an LLM agent to classify each candidate obtained from the previous step.

For each fix chain, a \texttt{GPT-5.6 Sol} agent, configured as in \S~\ref{sec:benchmark:report:thirdparty}, receives the vulnerability metadata and reports, commit messages, and each candidate function before and after the fix (Figure~\ref{fig:llm-prompts}).
At the vulnerable revision $\rho$, it can inspect the repository through four read-only tools: \texttt{git\_show}, \texttt{git\_log}, \texttt{list\_files}, and \texttt{read\_file}~\cite{yang2024swe}.
Following the \emph{ReAct} framework~\cite{yao2022react}, the agent interleaves reasoning with tool calls and returns a classification and a brief explanation of how each candidate relates to the vulnerability.

Each candidate function is assigned one of three categories: \textbf{Root cause}, when its logic in revision $\rho$ directly implements the vulnerability mechanism; \textbf{Supporting fix}, when its changes support the fix without implementing the mechanism; or \textbf{Incidental or unrelated}, for mechanical, stylistic, or unrelated changes.
The candidate function classification achieves 92.31\% accuracy at the vulnerability entry level as manually validated in \S~\ref{sec:benchmark:validation}.

After excluding entries without identified root cause functions, \emph{PrismVul} comprises 6,851 vulnerability entries across 831 OSS projects, covering 11 programming languages, 253 CWE categories, and 7,979 fix chains.

\subsection{Manual Validation}
\label{sec:benchmark:validation}

We manually validate report comment classification, anchor masking, and candidate function identification using samples of 384 report comments, 364 NVD descriptions, and 364 complete vulnerability entries, respectively.
These sizes follow Cochran's formula with finite population correction~\cite{cochran1977sampling}, a 95\% confidence level, $p=0.5$, and a 5\% margin of error.
Considering programming language coverage, the first two samples are expanded to 522 comments and 424 NVD descriptions.
For candidate function identification, we stratify vulnerabilities by language and the size of the candidate function set. We annotate all such functions and calculate vulnerability-level accuracy.

Two annotators with over five years of software development experience independently label the samples with the same evidence provided to the agent, but not its outputs.
Their labels yield Cohen's $\kappa$ values of 0.904, 0.952, and 0.903 for the three tasks, respectively~\cite{cohen1960coefficient}, with disagreements resolved through discussion.
On the manually labeled sample, agent outputs achieve accuracies of 93.30\%, 96.92\%, and 92.31\%, respectively.

\section{Study Design}
\label{sec:study}

We evaluate four technique families and two general bug localization methods on \emph{PrismVul} under two project settings and three historical data configurations.
The two settings examine localization within and across projects.
The three configurations evaluate scenarios with (1) no historical examples, (2) historical third-party reports, or  (3) historical post-fix summaries.
Each technique provides a ranking of functions in the vulnerable revision.
We evaluate the localization of the root cause functions, compare file- and function-level performance, and inspect whether techniques retrieve supporting fix functions.
We next detail the settings and data splits, techniques evaluated, and configurations and metrics.

\subsection{Evaluation Settings}
\label{sec:study:settings}

We use two project settings corresponding to the data-availability scenarios introduced in \S~\ref{sec:introduction}. Within-project evaluation measures how well a technique uses a project's own vulnerability history. Cross-project evaluation measures whether information learned generalizes across projects.

\looseness-1
For within-project evaluation, we order each project's vulnerabilities by the date of the latest fix commit.
We then split the data chronologically into 70\% training, 10\% validation, and 20\% test sets for projects with at least 10 entries.
This yields 73 projects.
For each project $p$, the sets are $\mathcal{T}_{\mathrm{train}}^{(p)}$, $\mathcal{T}_{\mathrm{val}}^{(p)}$, and $\mathcal{T}_{\mathrm{test}}^{(p)}$.
They support learning or historical reference, hyperparameter tuning where applicable, and evaluation, respectively.

For cross-project evaluation, we use 1,431 vulnerabilities from 758 projects with fewer than 10 entries as $\mathcal{T}_{\mathrm{transfer}}$.
We identify the earliest fix commit, $e$, in $\mathcal{T}_{\mathrm{transfer}}$. We group the $\mathcal{T}_{\mathrm{train}}^{(p)}$ sets and retain only entries for which all fix commits precede $e$.
The resulting $\mathcal{T}_{\mathrm{train}}^{\mathrm{transfer}}$ provides learning data or historical references.

Under both settings, techniques can operate either with or without historical third-party reports.
We then evaluate post-fix summaries as an alternative historical reference when third-party reports are unavailable. Both conditions retrieve from the same pool of historical entries, but rank and present them using their third-party reports and post-fix summaries, respectively, so the retrieved examples may differ. In both conditions, each retrieved example keeps its entry's vulnerable function locations and other metadata; only the report text differs.

\subsection{Evaluated Techniques}
\label{sec:study:techniques}

We evaluate four technique families that differ in their dependence on historical data and their access to the affected repository: statistical methods, ML, CoIR, and LLM agents. We also evaluate Agentless~\cite{xia2024agentless} and CoSIL~\cite{jiang2025cosil} to assess the performance of general bug localization methods in the localization of vulnerabilities.

\subsubsection{Statistical Methods}
\label{sec:study:techniques:statistical}

We use a statistical baseline to test whether vulnerabilities belonging to the same category, denoted by a CWE identifier, recur in the same functions.
Since individual CWE IDs can be too sparse to estimate recurrence reliably, we map each ID to a broader ancestor in the CWE hierarchy, termed its \emph{CWE representative} (CWE-R).
For each project $p$, $\mathrm{freq}_p(f,c)$ counts entries in $\mathcal{T}_{\mathrm{train}}^{(p)}$ with CWE-R $c$ whose root cause functions include $f$.
Given a test entry's CWE-Rs, we rank functions by these frequencies. %
CWE-R provides a report-independent signal to establish a baseline based only on recurrence.
We evaluate it only within projects since this method can rank only functions previously observed as vulnerable in the same project.

\subsubsection{Machine Learning}
\label{sec:study:techniques:ml}

We select five classical ML methods that support sparse text features and can be trained on per-project histories.
We evaluate TF-IDF $k$-Nearest Neighbours (kNN), Decision Tree, Random Forest, Logistic Regression, and Complement Naive Bayes.

For each project $p$, reports are encoded as TF-IDF vectors fitted on $\mathcal{T}_{\mathrm{train}}^{(p)}$.
Let $F^*(v)$ denote the root cause functions of entry $v$, and let
$\mathcal{F}_{\mathrm{train}}^{(p)}
=\bigcup_{v\in\mathcal{T}_{\mathrm{train}}^{(p)}}F^*(v)$
denote all root cause functions observed in the project's training set.
Each entry's ground truth is encoded as a multi-hot vector over $\mathcal{F}_{\mathrm{train}}^{(p)}$.

Given a test report, kNN orders the $k$ most similar training entries by cosine similarity on the report text; it then  scores root cause functions from each entry based on that entry's rank.
The other methods formulate localization as one-vs-rest multi-label classification. For each function $f\in\mathcal{F}_{\mathrm{train}}^{(p)}$, they define a binary prediction task. A training entry is positive if its root cause function set contains $f$, and otherwise negative.
At evaluation time, the methods rank functions by their similarity scores, predicted probabilities, or decision scores and return the top $K$.
Since they can rank only functions in $\mathcal{F}_{\mathrm{train}}^{(p)}$, we evaluate ML methods only within projects.

\subsubsection{Code Information Retrieval}
\label{sec:study:techniques:coir}

CoIR ranks functions extracted from the vulnerable revision.
The report is the query, and each extracted function is a document represented by $\psi(f)$, comprising its body and containing file path.
We evaluate BM25, a classic sparse retrieval method~\cite{robertson2009probabilistic},
and dense retrievers from the Qwen3 Embedding and SweRank families.
We use \texttt{Qwen3-Embedding-0.6B} for its code retrieval performance and manageable cost~\cite{zhang2025qwen3}, and \texttt{SweRankEmbed-Large} for its state-of-the-art performance on SWE-Bench-Lite and LocBench~\cite{reddy2025swerank, jimenez2024swe, chen2025locagent}.

Dense retrieval ranks report--code pairs by cosine similarity.
It first retrieves files represented by paths and then ranks their functions using $\psi(f)$. We evaluate two configurations for the dense retrieval:
the \emph{retriever-only} configuration simply returns the ranked functions, whereas the \emph{retrieve-and-rerank} configuration reassesses the highest-ranked functions to test whether a more expensive reranking model can improve the retrieved results.
We use \texttt{Qwen3-Reranker-4B} for Qwen3-Embedding and \texttt{SweRankLLM-Large} for SweRankEmbed, following the pairings reported in their original studies.
We evaluate dense retrievers without adaptation (\emph{zero-shot}) and after contrastive fine-tuning on historical reports paired with ground-truth files and functions.
For within-project, we fine-tune separate retrievers for each project on $\mathcal{T}_{\mathrm{train}}^{(p)}$; for cross-project, we fine-tune shared retrievers on the pooled $\mathcal{T}_{\mathrm{train}}^{\mathrm{transfer}}$.
Configurations are detailed in \S~\ref{sec:study:experiment}.

\subsubsection{LLM Agents}
\label{sec:study:techniques:agents}

LLM agents use mini-swe-agent~\cite{miniSWE} equipped with shell commands to obtain ranked functions. We evaluate \texttt{GPT-5.6 Sol}, \texttt{Qwen3.7-Plus}, and \texttt{DeepSeek-V4-Pro} under the same harness to examine whether findings hold across model families. For each task, the agent has access solely to the vulnerable revision; to prevent it from locating the fixed revision, the agent additionally does not have access to the version-control history.

We evaluate two agent configurations, \emph{zero-shot} and \emph{retrieval-augmented in-context learning (RAG-ICL)}, while keeping the backbone weights fixed.
Zero-shot agents receive the third-party report and repository exploration instructions.
RAG-ICL agents additionally receive up to five historical examples retrieved by BM25.
For each historical data configuration, we build a separate index of third-party reports or post-fix summaries.
Each retrieved example pairs its text with the corresponding vulnerability's CWE ID and root cause function paths and signatures.
Historical examples are drawn from $\mathcal{T}_{\mathrm{train}}^{(p)}$ within projects and $\mathcal{T}_{\mathrm{train}}^{\mathrm{transfer}}$ across projects.
Figure~\ref{fig:llm-prompts} presents the prompts, and \S~\ref{sec:study:experiment} provides the configurations.

\subsubsection{General Bug Localization}

To assess their applicability in vulnerability localization, we additionally evaluate Agentless~\cite{xia2024agentless} and CoSIL~\cite{jiang2025cosil}, which perform hierarchical and iterative repository-level localization, respectively, using GPT-5.6 Sol as the backbone. We follow the localization procedures of the original approaches with our third-party reports as input.

\subsection{Experimental Setup}
\label{sec:study:experiment}

\subsubsection{Implementation and Configuration}
\label{sec:study:experiment:configuration}

We implement statistical and ML methods using scikit-learn. The statistical baseline requires no tuning; ML selects TF-IDF and classifier settings by validation Recall@5, using defaults when $|\mathcal{T}_{\mathrm{val}}^{(p)}|<5$. BM25 tunes $k_1$ and $b$ on within-project training chains, defaulting to $(1.5,0.75)$ when fewer than five chains are available and across projects. Dense retrievers use Sentence Transformers with Multiple Negatives Ranking Loss and 1,024 token inputs. Within projects, separate file- and function-level retrievers are trained per project; across projects, shared retrievers are trained on $\mathcal{T}_{\mathrm{train}}^{\mathrm{transfer}}$ for one epoch. Retrieval ranks functions from top 50 files and reranks the top 100. Table~\ref{tab:implementation} lists main configurations; complete search spaces are provided in the accompanying artifact (\S~\ref{sec:data-availability}).

\begin{table}[t]
\centering
\caption{Model-specific configurations ($\eta$: learning rate; $B$: batch size).}
\label{tab:implementation}
\vspace{-5pt}
\scriptsize
\setlength{\tabcolsep}{1.8pt}
\renewcommand{\arraystretch}{1.05}
\begin{tabular}{@{}lll@{}}
\toprule
\textbf{Family} & \textbf{Model} & \textbf{Configuration} \\
\midrule
Retriever & Qwen3-Embedding & Full; $\eta=2\times10^{-5}$; $B\leq16$; $\leq8$ epochs \\
Retriever & SweRankEmbed & LoRA-16; $\eta=10^{-4}$; $B\leq8$ \\
\multirow{3}{*}{Reranker} & \multirow{3}{*}{Qwen3/SweRank}
& $\mathcal{T}_{\mathrm{train}}^{(p)}$ per project (within) \\
& & Pooled $\mathcal{T}_{\mathrm{train}}^{\mathrm{transfer}}$ (cross); $\leq20$K training pairs \\
& & LoRA-16; $\eta=5\times10^{-5}$; $B=8$; 1 epoch \\
Agent & GPT-5.6 Sol & Fixed; \texttt{xhigh}; seed 42 \\
Agent & Qwen3.7/DSeek-V4 & Fixed; temp. 0; top-$p$ 1; seed 42 \\
\bottomrule
\end{tabular}
\vspace{-10pt}
\end{table}

\begin{table}[t]
\centering
\scriptsize
\setlength{\tabcolsep}{2.5pt}
\caption{Within-project function localization with historical third-party reports. Best results are \textbf{bolded}.}
\vspace{-5pt}
\label{tab:rq1-within}
\begin{tabular}{@{}l ccccc@{}}
\toprule
\textbf{Technique} & Hit@1 & Hit@5 & Recall@5 & MRR@5 & nDCG@5 \\
\midrule
\multicolumn{6}{l}{\textbf{\textit{Statistical Methods}}} \\
\quad CWE frequency
&  0.00 &  1.21 &  1.21 &  0.39 &  0.59 \\
\midrule
\multicolumn{6}{l}{\textbf{\textit{Machine Learning}}} \\
\quad TF-IDF kNN
&  6.24 & 11.07 & 10.26 &  7.89 &  8.29 \\
\quad Decision Tree
&  4.22 &  8.04 &  7.69 &  5.53 &  6.00 \\
\quad Random Forest
&  4.50 & 10.14 &  9.68 &  6.51 &  7.20 \\
\quad Logistic Regression
&  6.03 & 10.02 &  9.21 &  7.55 &  7.78 \\
\quad Complement Naive Bayes
&  6.25 & 10.49 &  9.94 &  7.69 &  8.09 \\
\midrule
\multicolumn{6}{l}{\textbf{\textit{Code Retrieval}}} \\
\multicolumn{6}{l}{\textit{Sparse}} \\
\quad BM25
& 13.02 & 26.55 & 24.67 & 18.30 & 19.33 \\
\multicolumn{6}{l}{\textit{Dense, retriever-only}} \\
\quad Qwen3-Embed-0.6B
& 33.95 & 53.40 & 50.34 & 41.41 & 42.25 \\
\quad SweRankEmbed-Large
& 40.42 & 58.80 & 54.00 & 47.47 & 47.18 \\
\multicolumn{6}{l}{\textit{Dense, retrieve-and-rerank}} \\
\quad Qwen3
& 48.72 & 67.29 & 63.08 & 56.24 & 55.96 \\
\quad SweRank
& 46.87 & 67.10 & 62.17 & 54.96 & 54.85 \\
\midrule
\multicolumn{6}{l}{\textbf{\textit{LLM Agents}}} \\
\quad GPT-5.6 Sol
& \textbf{76.24} & \textbf{89.32} & 85.53 & \textbf{81.40} & \textbf{80.48} \\
\quad Qwen3.7-Plus
& 67.07 & 83.62 & 80.62 & 73.77 & 74.26 \\
\quad DeepSeek-V4-Pro
& 71.62 & 88.84 & \textbf{86.09} & 78.20 & 78.85 \\
\bottomrule
\end{tabular}
\vspace{-15pt}
\end{table}

\begin{table}[t]
\centering
\scriptsize
\setlength{\tabcolsep}{2.5pt}
\caption{Cross-project function localization with historical third-party reports. Best results are \textbf{bolded}.}
\vspace{-5pt}
\label{tab:rq1-cross}
\begin{tabular}{@{}l rrrrr@{}}
\toprule
\textbf{Technique} & Hit@1 & Hit@5 & Recall@5 & MRR@5 & nDCG@5 \\
\midrule
\multicolumn{6}{l}{\textbf{\textit{Code Retrieval}}} \\
\multicolumn{6}{l}{\textit{Retriever-only}} \\
\quad Qwen3-Embed-0.6B
& 37.27 & 59.01 & 53.78 & 45.27 & 45.53 \\
\quad SweRankEmbed-Large
& 36.32 & 60.03 & 55.68 & 45.24 & 46.44 \\
\multicolumn{6}{l}{\textit{Retrieve-and-rerank}} \\
\quad Qwen3
& 46.04 & 66.12 & 60.94 & 53.99 & 53.72 \\
\quad SweRank
& 45.15 & 66.20 & 60.97 & 53.59 & 53.52 \\
\midrule
\multicolumn{6}{l}{\textbf{\textit{LLM Agents}}} \\
\quad GPT-5.6 Sol
& 68.31 & 84.04 & 80.06 & 74.71 & 74.41 \\
\quad Qwen3.7-Plus
& 64.27 & 80.99 & 77.48 & 70.86 & 71.20 \\
\quad DeepSeek-V4-Pro
& \textbf{71.69} & \textbf{84.95} & \textbf{81.76} & \textbf{77.18} & \textbf{76.79} \\
\bottomrule
\end{tabular}
\vspace{-15pt}
\end{table}

LLM agents follow a 100 step limit and a 30 second command timeout.
GPT-5.6 Sol leaves temperature and top-$p$ unset because of API restrictions. A rule-based monitor blocks web and version-history tools before execution, and if we encounter any violation during trajectory audit, we rerun it.

\subsubsection{Evaluation Metrics}
\label{sec:study:experiment:metrics}

Our localization metrics use root cause functions as ground truth since they directly implement the reported vulnerability. RQ3b separately examines whether the techniques retrieve supporting fix functions needed to complete the fix.
We report Hit@1, Hit@5, Recall@5, MRR@5, and nDCG@5, focusing on a limited inspection budget motivated by practitioners' expectations for fault localization~\cite{kochhar2016practitioners}.

Let $G$ denote the ground-truth functions and $P_K$ the top-$K$ predictions.
\textbf{Hit@$K$} indicates whether $P_K$ intersects $G$.
\textbf{Recall@$K$} measures coverage of $G$ within $P_K$.
\textbf{Mean Reciprocal Rank (MRR@$K$)} averages the reciprocal rank of the first correct prediction, assigning zero if none appears within the top $K$.
\textbf{Normalized Discounted Cumulative Gain (nDCG@$K$)} discounts correct predictions at lower ranks and normalizes against the ideal ranking, using binary relevance.

To complement function-level evaluation, we derive file rankings by mapping ranked functions to source files.
Ground-truth files are those containing root cause functions.
For function- and file-level evaluation, metrics are computed against each fix chain's ground truth, averaged across chains within each vulnerability entry, and then across entries within each project. We report the macro-average across projects.

\section{Evaluation}
\label{sec:evaluation}

In this section, we present the evaluation results on \emph{PrismVul}, organized around the three research questions in \S~\ref{sec:introduction}.

\subsection{RQ1: Effectiveness and Generalization}
\label{sec:evaluation:rq1}

RQ1 compares technique families under a common condition in which historical third-party reports are available as references.
We study effectiveness within projects with sufficient histories in RQ1a (\S~\ref{sec:evaluation:rq1:within}), and generalization to projects with limited histories using information from other projects in RQ1b (\S~\ref{sec:evaluation:rq1:cross}).
We also assess the applicability of general bug localization methods in both project settings in RQ1c (\S~\ref{sec:evaluation:rq1:compare}).

\subsubsection{RQ1a: Localization Effectiveness within Projects}
\label{sec:evaluation:rq1:within}

Table~\ref{tab:rq1-within} reports function-level performance on the complete within-project test set.

\textbf{Performance differs markedly across technique families, with LLM agents leading.}
The statistical baseline and ML methods show limited effectiveness, with TF-IDF kNN reaching 10.26\% Recall@5.
CoIR improves Recall@5 against kNN by up to 52.82~pp, with reranking adding at least 8.17~pp over retrieval alone, while every agent backbone exceeds 80\%.
The statistical and ML methods can rank only functions observed during training.
For 88.67\% of test entries, none of the root cause functions had appeared in the corresponding training set, limiting their project macro Recall@5 to 13.96\%.
On the 107 entries whose root cause functions were all observed during training, the ML methods reach up to 62.19\% Recall@5.

\textbf{Agent performance remains consistently high regardless of the project.}
To examine whether their aggregate results hold for different projects, Figure~\ref{fig:rq1-perproject} compares the best-performing agent with the best-performing reranked dense retriever, the strongest non-agent configuration in Table~\ref{tab:rq1-within}.
It shows a median project-level Recall@5 of approximately 95\% for DeepSeek-V4-Pro, compared with approximately 64\% for the Qwen3 reranked dense retriever.
The agent also exhibits a narrower interquartile range, indicating more concentrated performance across projects.
Its strong aggregate performance is therefore not driven solely by a few highly successful projects.
These findings hold for other agents and dense retrieval models as well.

\subsubsection{RQ1b: Generalization Across Projects}
\label{sec:evaluation:rq1:cross}

In this RQ, we focus on dense retrieval and LLM agents, the strongest families in RQ1a, since they directly search the vulnerable revision rather than merely relying on previously observed function labels.
Table~\ref{tab:rq1-cross} reports their performance on $\mathcal{T}_{\mathrm{transfer}}$.

\newsavebox{\rqperprojbox}
\newsavebox{\rqlangbox}
\newsavebox{\rqsizebox}

\sbox{\rqperprojbox}{%
    \begin{minipage}[t]{0.44\columnwidth}
        \centering
        \includegraphics[width=\linewidth]{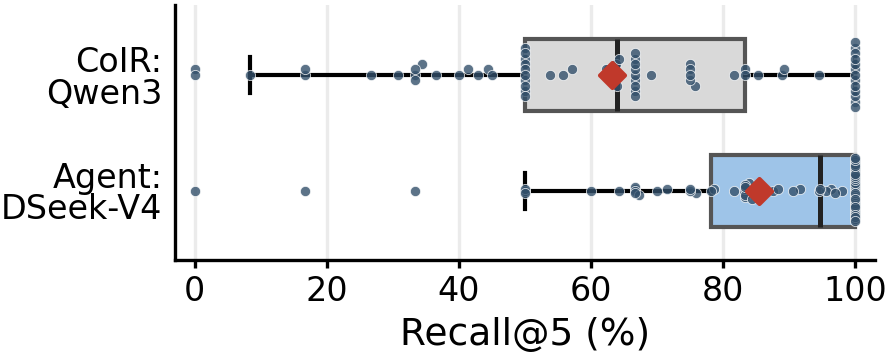}
        \vspace{-20pt}
        \captionof{figure}{Project Rec@5 distributions for CoIR and LLM agent with best performance.}
        \label{fig:rq1-perproject}
    \end{minipage}%
}

\sbox{\rqlangbox}{%
    \begin{minipage}[t]{0.56\columnwidth}
        \centering
        \includegraphics[width=\linewidth]{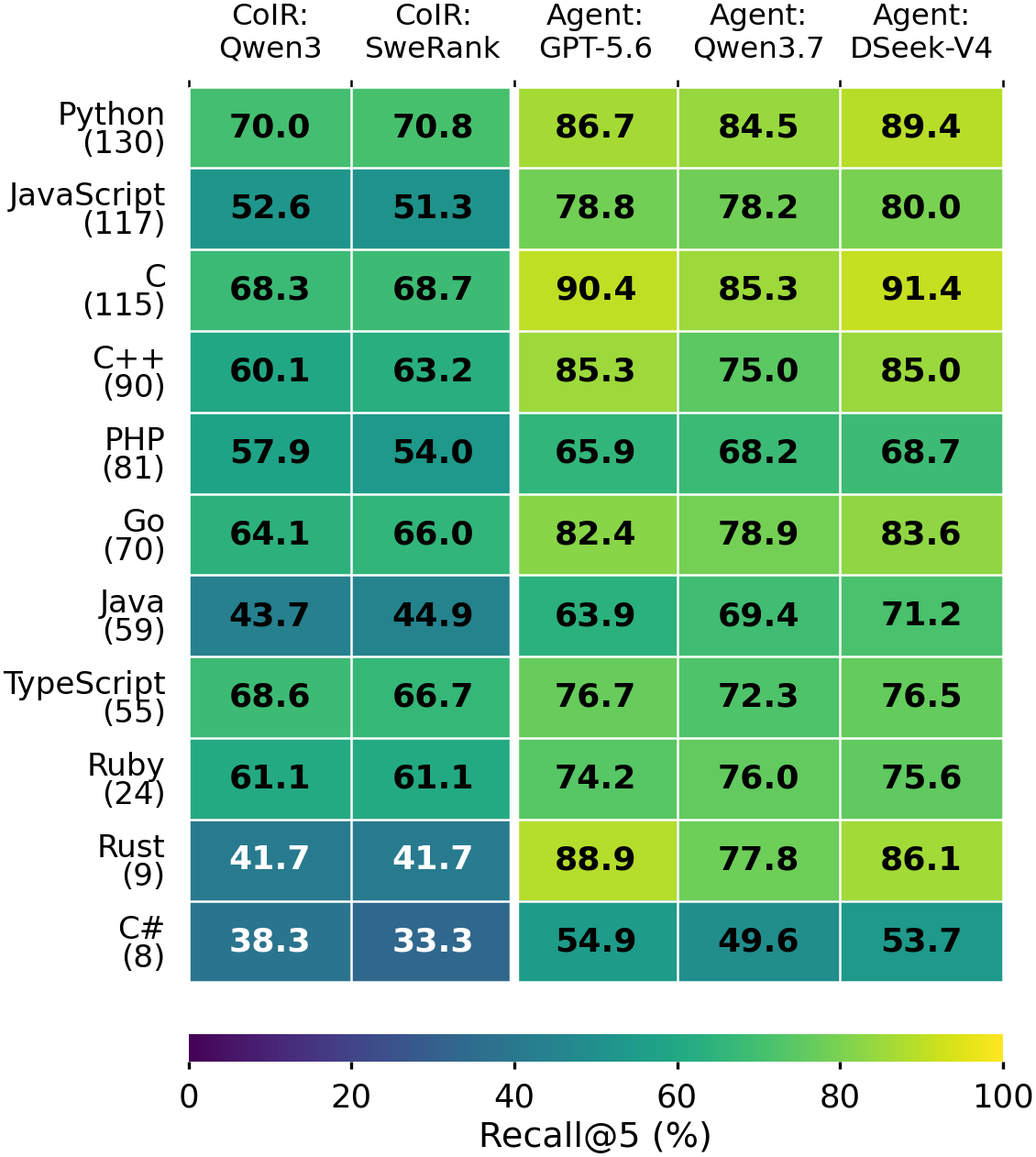}
        \vspace{-20pt}
        \captionof{figure}{Cross-project Rec@5 by project language (project counts in parentheses).}
        \label{fig:rq1-cross-language}
    \end{minipage}%
}

\sbox{\rqsizebox}{%
    \begin{minipage}[t]{0.43\columnwidth}
        \centering
        \includegraphics[width=\linewidth]{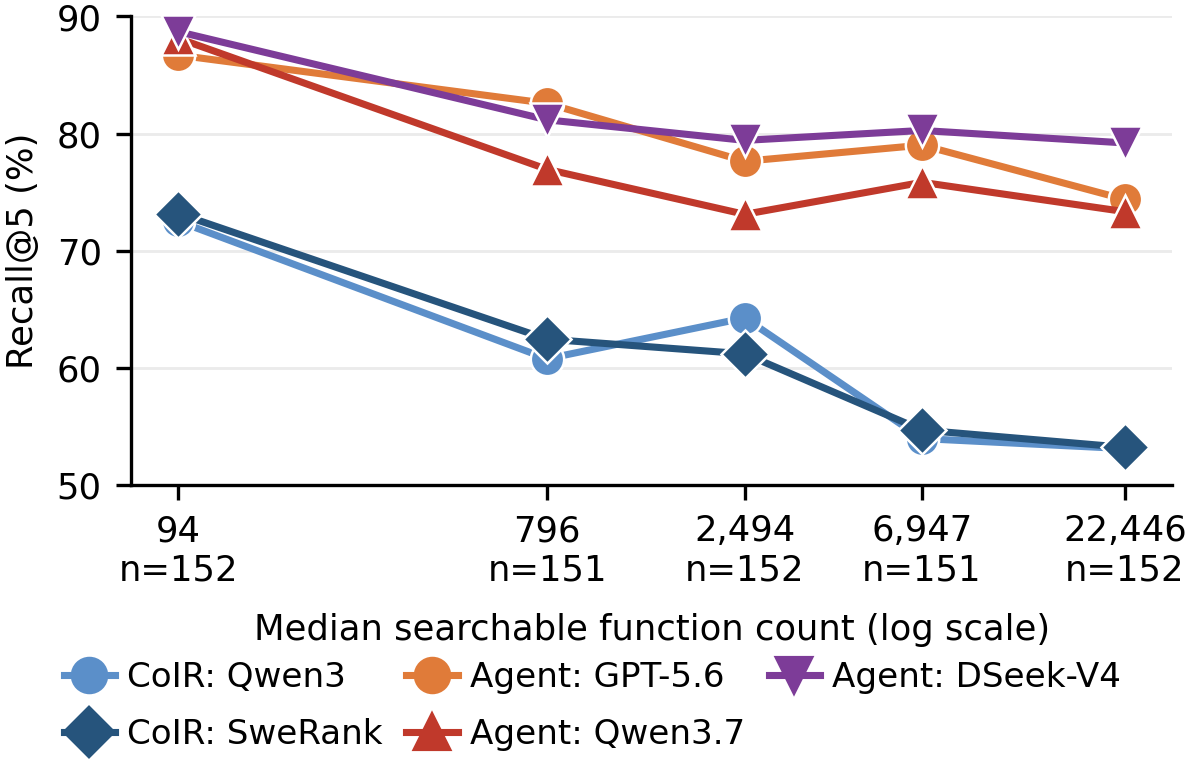}
        \vspace{-21pt}
        \captionof{figure}{Cross-project Rec@5 by repository size.}
        \label{fig:rq1-cross-size}
    \end{minipage}%
}

\begin{figure}[t]
    \vspace{-5pt}
    \centering
    \begin{minipage}[t]{0.43\columnwidth}
        \vspace{0pt}
        \usebox{\rqperprojbox}\par
        \vspace{15pt}
        \usebox{\rqsizebox}
    \end{minipage}\hfill
    \begin{minipage}[t]{0.56\columnwidth}
        \vspace{0pt}
        \usebox{\rqlangbox}
    \end{minipage}
    \vspace{-15pt}
\end{figure}

\textbf{LLM agents demonstrate strong localization performance across projects.}
Using historical information from other projects, agents achieve at least 77.48\% Recall@5, compared with approximately 61\% for reranked dense retrieval.
We further investigate performance across languages and repository size (Figure~\ref{fig:rq1-cross-language} -- ~\ref{fig:rq1-cross-size}).
\textbf{Effectiveness varies across languages and repository sizes.}
Agent Recall@5 falls below 72\% on Java, PHP, and C\#.
We divide projects into five equally sized groups by their median number of functions.
Recall@5 decreases as repositories grow, reaching approximately 53\% for CoIR while remaining above 73\% for agents in the largest group.
Agents still lead in every language and size group.

\subsubsection{RQ1c: Comparison with General Bug Localization}
\label{sec:evaluation:rq1:compare}

\textbf{General bug localization methods remain less effective than LLM agents for vulnerability localization.}
Table~\ref{tab:general-bug-localization} compares Agentless and CoSIL with the GPT-5.6 Sol agent under the RQ1a and RQ1b settings.
Both general bug localization methods achieve lower Recall@5 than the agent within and across projects.
The following case illustrates how these methods differ in locating the logic responsible for a security vulnerability.
In Firefox CVE-2025-10530, a crafted Android intent URI could bypass a scheme validation check and trigger a restricted authentication flow.
Agentless and CoSIL rank code in \texttt{GeckoSession.java} that handles the resulting request, but miss \texttt{IntentUtils.getSafeIntent}, which performs the relevant scheme validation.
The GPT-5.6 Sol agent ranks this validation function third and thereby reaches the logic responsible for the bypass.

\subsection{RQ2: Ablation on Historical Report Utility}
\label{sec:evaluation:rq2}

Unlike RQ1, which compares technique families with historical third-party reports, RQ2 fixes the technique and test entries while varying the historical data.
RQ2a compares leveraging third-party reports with no history, while RQ2b compares third-party reports with post-fix summaries as the historical data.
We focus on CoIR and LLM agents because only they support no-history evaluation through pretrained retrievers and zero-shot inference.
For CoIR, we use retrieve-and-rerank configurations because they outperform retriever-only configurations in RQ1.

\subsubsection{RQ2a: Effect of Historical Third-Party Reports}
\label{sec:evaluation:rq2:effect}

For each technique, we compare results on the same test entries with and without third-party reports.
CoIR incorporates reports through fine-tuning, whereas agents receive retrieved examples through RAG-ICL.
In the no-history configurations, we use pretrained CoIR models and zero-shot agents.
Figure~\ref{fig:rq2-history} reports the within-project Recall@5 differences.

\newsavebox{\rqgbltablebox}
\newsavebox{\rqhistorybox}
\newsavebox{\rqcwerbox}

\sbox{\rqgbltablebox}{%
    \begin{minipage}[t]{0.43\columnwidth}
        \centering
        \captionof{table}{Rec@5 for general bug localization methods and agents.}
        \label{tab:general-bug-localization}
        \vspace{-6pt}
        {\fontsize{5.8}{6.5}\selectfont
        \setlength{\tabcolsep}{1.4pt}
        \renewcommand{\arraystretch}{1.05}
        \begin{tabular}{@{}lcc@{}}
        \toprule
        \textbf{Technique} & \textbf{Within} & \textbf{Cross} \\
        \midrule
        Agentless         & 59.41 & 56.86 \\
        CoSIL             & 49.54 & 61.94 \\
        GPT-5.6 Sol agent & \textbf{85.53} & \textbf{80.06} \\
        \bottomrule
        \end{tabular}}
    \end{minipage}%
}

\sbox{\rqhistorybox}{%
    \begin{minipage}[t]{0.43\columnwidth}
        \centering
        \includegraphics[width=\linewidth]
        {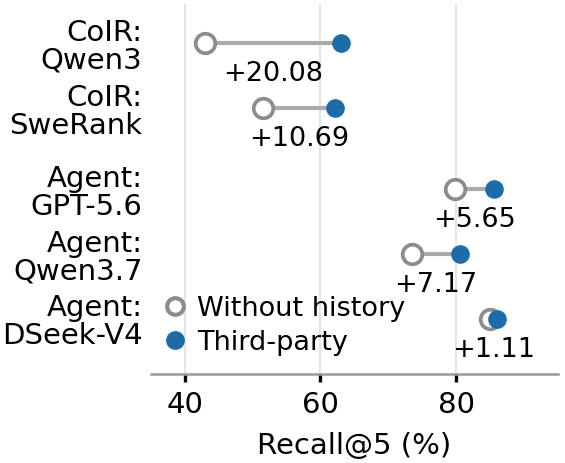}
        \vspace{-23pt}
        \captionof{figure}{Within-project Rec@5 w/ and w/o third-party reports.}
        \label{fig:rq2-history}
    \end{minipage}%
}

\sbox{\rqcwerbox}{%
    \begin{minipage}[t]{0.55\columnwidth}
        \centering
        \includegraphics[width=\linewidth]
        {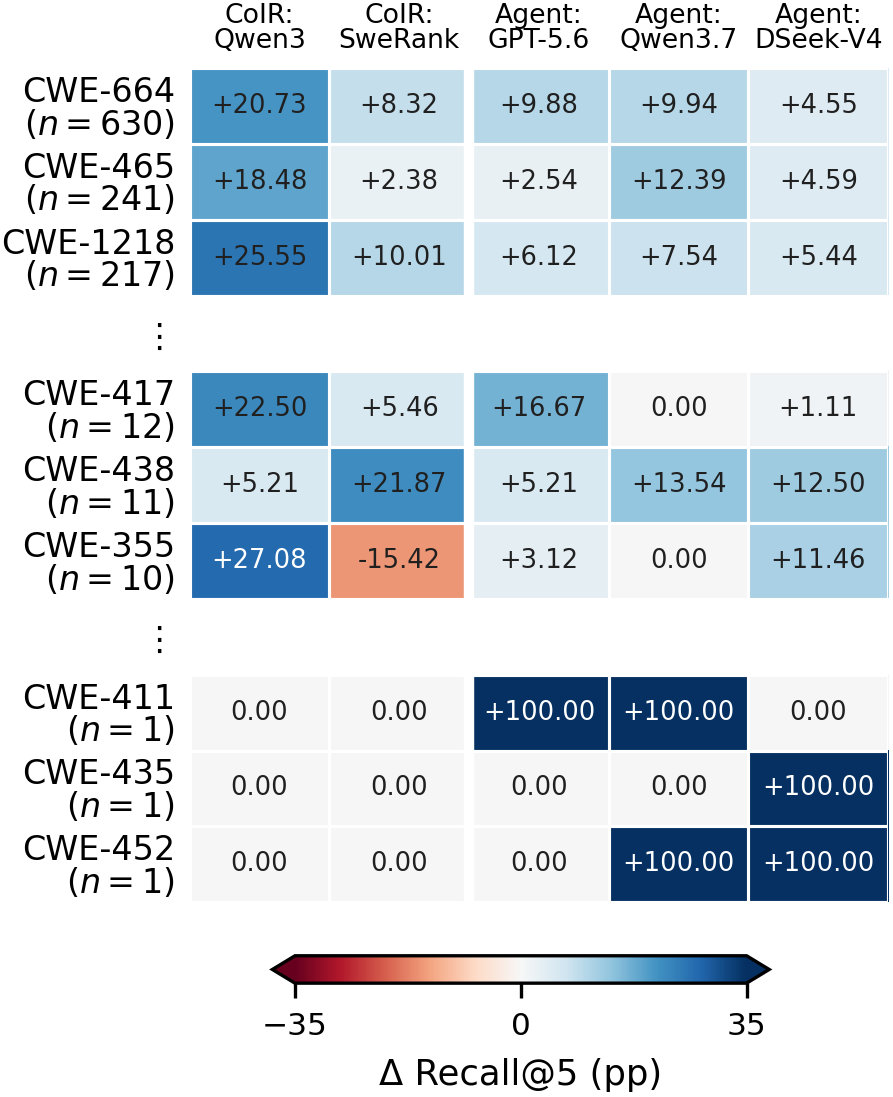}
        \vspace{-23pt}
        \captionof{figure}{Rec@5 gains from historical third-party reports across target CWE-Rs.}
        \label{fig:rq2-cwer-delta}
    \end{minipage}%
}

\begin{figure}[!t]
    \vspace{-5pt}
    \centering
    \begin{minipage}[t]{0.40\columnwidth}
        \vspace{-5pt}
        \usebox{\rqgbltablebox}\par
        \vspace{4pt}
        \usebox{\rqhistorybox}
    \end{minipage}
    \hfill
    \begin{minipage}[t]{0.56\columnwidth}
        \vspace{0pt}
        \usebox{\rqcwerbox}
    \end{minipage}
    \vspace{-15pt}
\end{figure}

\textbf{Historical third-party reports benefit both technique families, but differently.}
Figure~\ref{fig:rq2-history} shows Recall@5 gains of up to 20.08~pp for CoIR and 7.17~pp for agents, although the CoIR performance remains below that of the zero-shot agents.
At the fix-chain level, the paired Wilcoxon signed-rank tests show that RAG-ICL significantly improves Recall@5 for GPT-5.6 and Qwen3.7 in both settings ($p<10^{-8}$)~\cite{frank1945}.
To assess whether these gains depend on weakness frequency, Figure~\ref{fig:rq2-cwer-delta} breaks them down by CWE representatives (CWE-Rs).
\textbf{RAG-ICL provides more consistent gains across less frequent CWE-Rs.}
All configurations improve on the most represented categories, but CoIR gains become more variable for categories with fewer historical entries, whereas agent gains remain consistent and substantial.
CoIR depends on training set coverage, while agents can use reports to guide repository exploration and gather additional code context.

\textbf{Third-party reports change how agents investigate the repository and select candidate functions.}
For each fix chain, Figure~\ref{fig:rq2-agent-outcomes} compares RAG-ICL with zero-shot using the same backbone, labeling the outcome \emph{positive}, \emph{degraded}, or \emph{unchanged} by Recall@5 and, when tied, the first correct rank.
Positive outcomes are about twice the degraded ones for GPT and Qwen.
These outcomes may be explained in light of the fact that RAG-ICL increases repository exploration before agents return candidate vulnerable functions, showing that in this configuration, agents incorporate a more comprehensive view of the repository.
Historical reports therefore encourage further investigation and candidate selection over earlier (and less costly) termination.

\subsubsection[RQ2b: Historical Retrieval with Post-Fix Summaries]{RQ2b: Substitution with Post-Fix Summaries}
\label{sec:evaluation:rq2:surrogate}

In this scenario, we keep the third-party reports describing target vulnerabilities solely as evaluation inputs.
For CoIR, we compare models fine-tuned on post-fix summaries with those fine-tuned on third-party reports.
For agents, we compare the retrieval of historical examples based on third-party reports and post-fix summaries.
Each selected entry retains its root cause locations and other metadata.

\begin{figure}[!t]
    \vspace{-5pt}
    \centering
    \begin{minipage}[t]{0.53\columnwidth}
        \vspace{0pt}
        \centering
        \includegraphics[width=\linewidth]{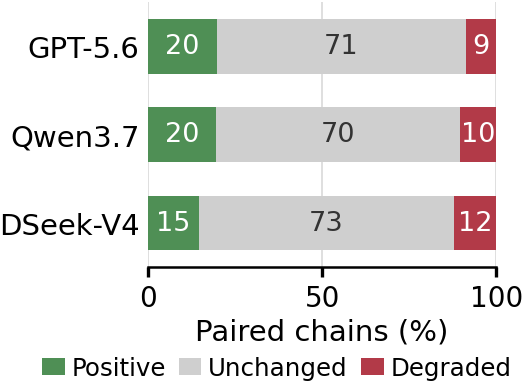}
        \vspace{-18pt}
        \captionof{figure}{Paired effects of third-party reports on agents.}
        \label{fig:rq2-agent-outcomes}
    \end{minipage}\hfill
    \begin{minipage}[t]{0.46\columnwidth}
        \vspace{0pt}
        \centering
        \includegraphics[width=\linewidth]{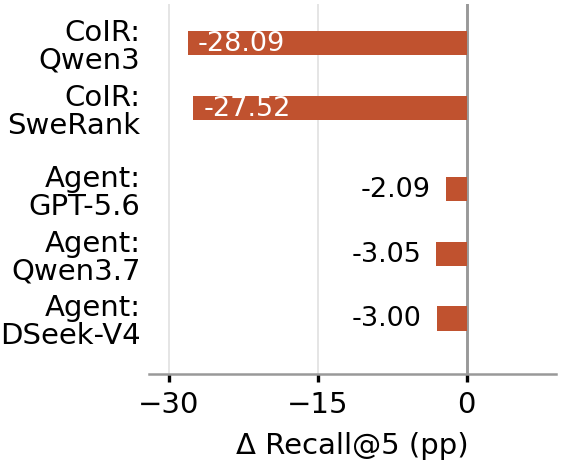}
        \vspace{-17pt}
        \captionof{figure}{Within-project Rec@5 loss after report substitution.}
        \label{fig:rq2-postfix}
    \end{minipage}
    \vspace{-17pt}
\end{figure}

\textbf{Post-fix summaries provide a feasible substitute for agent-based localization.}
When third-party reports are unavailable, post-fix summaries can serve as alternative historical references for agents.
In within-project settings, the agents obtain 77.57\%--83.44\% Recall@5 with post-fix summaries, only 2.09--3.05~pp below their performance with third-party reports (Figure~\ref{fig:rq2-postfix}).
However, this feasibility does not extend equally to CoIR, whose Recall@5 decreases by over 27~pp when fine-tuned on post-fix summaries.
To help interpret this contrast, RQ3a compares information contained in third-party reports and post-fix summaries (\S~\ref{sec:evaluation:rq3:factors}).

\subsection{RQ3: Localization Challenges and Mitigation}
\label{sec:evaluation:rq3}

Having established the overall effectiveness of techniques and the utility of historical reports, RQ3 examines localization difficulties and how these limitations may be mitigated.

\subsubsection{RQ3a: Factors Associated with Localization Difficulty}
\label{sec:evaluation:rq3:factors}

Many localization failures are partial, with some but not all root cause functions identified.
We examine whether these omissions are associated with the number of root cause functions, their distribution across files and directories, or the technical evidence in the report.
We report within-project results; cross-project results exhibit the same overall patterns.

\begin{figure}[!t]
    \vspace{-5pt}
    \centering
    \begin{minipage}[t]{0.42\columnwidth}
        \vspace{0pt}
        \centering
        \includegraphics[width=\linewidth]{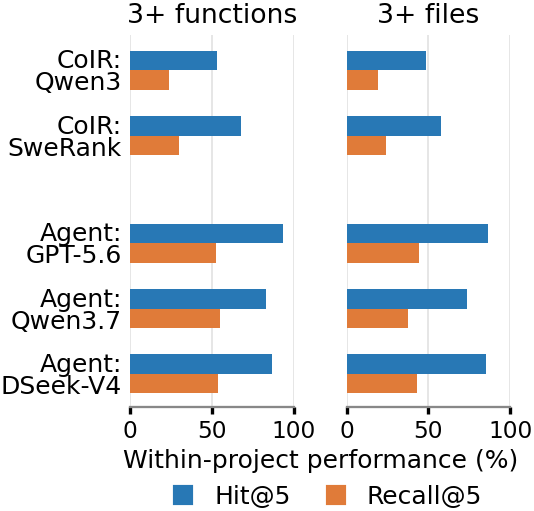}
        \vspace{-22pt}
        \captionof{figure}{Performance on multi-location vulnerabilities.}
        \label{fig:rq3a-scope}
    \end{minipage}\hfill
    \begin{minipage}[t]{0.55\columnwidth}
        \vspace{0pt}
        \centering
        \includegraphics[width=\linewidth]{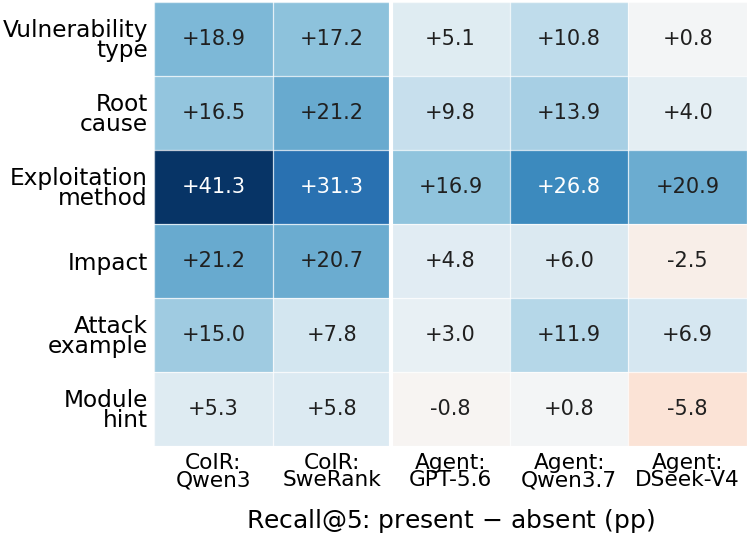}
        \vspace{-20pt}
        \captionof{figure}{Within-project Rec@5 differences by report field.}
        \label{fig:rq3a-report-fields}
    \end{minipage}
    \vspace{-16pt}
\end{figure}

\textbf{Multi-location vulnerabilities are often detected but only partially localized.}
Figure~\ref{fig:rq3a-scope} shows that agents achieve above 73\% Hit@5 but below 55\% Recall@5 when vulnerabilities span at least three functions or files.
CoIR shows the same pattern at lower performance, and the cross-project results are consistent.
The challenge is therefore finding distributed root cause functions, not merely one relevant location.

To characterize the technical evidence in each report, we define six fields inspired by NIST's Vulntology~\cite{nistVulntology}: \texttt{vulnerability type}, \texttt{root cause}, \texttt{exploitation method}, \texttt{impact}, \texttt{attack example}, and \texttt{module hint}.
We use \texttt{GPT-5.6 Sol} to annotate these fields, requiring each assigned field to be supported by a verbatim span from the report.
We validate the extraction on 334 reports using the procedure in \S~\ref{sec:benchmark:validation}, obtaining Cohen's $\kappa$ of 0.898 and 91.02\% accuracy.
\textbf{Exploitation details are most consistently associated with successful localization.}
Figure~\ref{fig:rq3a-report-fields} compares Recall@5 between reports that contain each field and those that do not.
The presence of an exploitation method is associated with the largest difference across techniques.
Root causes and attack examples are also associated with higher Recall@5, whereas module hints show little difference.
\textbf{Post-fix summaries contain similar broad fields but less concrete evidence.}
They contain similar numbers of fields but reduce the mean length from 646 to 209 characters.
Among entries whose third-party reports contain attack examples, only 51.2\% retain them in the corresponding summaries.
This helps explain the RQ2b finding that agents can combine limited textual evidence with repository inspection, whereas CoIR is more sensitive to the loss of such evidence.

\subsubsection{RQ3b: Localization Granularity and Repair Scope}
\label{sec:evaluation:rq3:scope}

We examine localization across code granularity and repair scope.
At the code level, we compare file- and function-level Recall@5, deriving file rankings from the earliest occurrence of their functions.
At the repair level, after retrieving at least one root cause function, Hit@10 and Recall@10 measure supporting fix function predictions, while Complete@10 requires the presence of both root cause and supporting fix sets.

\textbf{A clear file-to-function localization gap exists across techniques.}
Table~\ref{tab:rq3b-scope} shows within-project gaps of approximately 20~pp for CoIR and 9~pp for agents.
Cross-project gaps exceed 20~pp and remain below 13~pp, respectively.
Thus, identifying a relevant file does not ensure locating its root cause functions.
\textbf{Agents retrieve more supporting fix functions, but complete coverage remains limited.}
With a root cause function retrieved, all agents outperform CoIR in supporting fix function Hit@10 and Recall@10, but the best Complete@10 is only 55.69\%, with a similar limitation on unseen projects.
Even the strongest agent therefore cannot reliably identify all root cause and supporting fix functions that developers need to modify.

\subsubsection{RQ3c: Localization Failure Mitigation}
\label{sec:evaluation:rq3:mitigation}

Agents still omit some root cause and supporting fix functions.
Using Tree-sitter, we test whether omitted functions call, are called by, or share a caller with retrieved functions at each vulnerable repository revision~\cite{treeSitter}.
Because resolving these relations for every test entry is costly, we analyze Chromium, XWiki, MongoDB, GPAC, and Python/CPython, which have sufficient vulnerability entries, span different languages, and contain enough cases in which agents retrieve only part of the ground truth.
We compare missed root cause functions with top-five predictions and missed supporting fix functions with correctly retrieved root cause functions.

\begin{table}[!t]
\centering
\begin{minipage}[t]{0.58\columnwidth}
\vspace{0pt}
\centering
\captionof{table}{Within-project localization and repair coverage (\%).}
\label{tab:rq3b-scope}
\vspace{-8pt}
{\fontsize{6.2}{6.5}\selectfont
\setlength{\tabcolsep}{0.8pt}
\renewcommand{\arraystretch}{1.0}
\resizebox{\linewidth}{!}{%
\begin{tabular}{@{}lrrrrrr@{}}
\toprule
& \multicolumn{3}{c}{\textbf{Code R@5}}
& \multicolumn{3}{c}{\textbf{Repair @10}} \\
\cmidrule(lr){2-4}\cmidrule(l){5-7}
\textbf{Technique} & File & Func. & Gap & Hit & Recall & Complete \\
\midrule
Qwen3    & 82.81 & 63.08 & 19.73 & 44.81 & 29.99 & 16.89 \\
SweRank  & 82.79 & 62.17 & 20.62 & 49.83 & 38.56 & 25.68 \\
GPT-5.6  & 94.86 & 85.53 &  9.33 & 71.45 & 60.41 & 43.72 \\
Qwen3.7  & 89.44 & 80.62 &  8.82 & 66.78 & 54.81 & 42.19 \\
DSeek-V4 & 95.01 & 86.09 &  8.92 & 76.02 & 66.50 & 55.69 \\
\bottomrule
\end{tabular}}}
\end{minipage}\hfill
\begin{minipage}[t]{0.40\columnwidth}
\vspace{0pt}
\centering
\captionof{table}{Call-relation coverage of missed functions (\%).}
\label{tab:rq3c-callgraph}
\vspace{-8pt}
{\fontsize{6.2}{6.5}\selectfont
\setlength{\tabcolsep}{1.1pt}
\renewcommand{\arraystretch}{1.0}
\begin{tabular*}{0.88\linewidth}{@{\extracolsep{\fill}}lccc@{}}
\toprule
\textbf{Root cause} & Callee & Caller & Shared \\
\midrule
GPT-5.6  & 15.9 & 11.3 & 11.0 \\
Qwen3.7  & 13.2 & 12.2 & 12.2 \\
DSeek-V4 & 12.0 & 14.1 & 12.2 \\
\midrule
\textbf{Supporting fix} & Callee & Caller & Shared \\
GPT-5.6  &  9.9 & 5.2 & 8.3 \\
Qwen3.7  &  9.0 & 4.8 & 6.9 \\
DSeek-V4 & 10.4 & 7.1 & 7.9 \\
\bottomrule
\end{tabular*}}
\end{minipage}
\vspace{-15pt}
\end{table}

\textbf{Call relations reveal opportunities to recover missed functions.} Table~\ref{tab:rq3c-callgraph} shows that direct caller and callee relations cover up to 27\% of missed root cause functions, rising to 38\% when shared callers are included. The same relations cover up to 25\% of missed supporting fix functions, suggesting that expanding along call relations could help recover functions omitted by agents.

\section{Threats to Validity}
\label{sec:threats}

\textbf{Construct validity.}
\emph{PrismVul}'s ground truth may include auxiliary edits, omit unchanged affected locations, or contain extraction, cross-revision matching, and classification errors despite human validation.
GPT-5.6 Sol assists ground-truth construction and is also evaluated as a localization agent, which may introduce model-specific bias.
On the 55 manually validated entries overlapping the test set, rescoring with the annotators' consensus labels changes each agent's Recall@5 by at most 0.11~pp, suggesting limited effects from residual errors.
Report comments may add evidence, but using descriptions alone lowers GPT-5.6's within-project Recall@5 only from 85.53\% to 82.45\%.
Top-$k$ results depend on the cutoff and definition of relevant code.

\textbf{Internal validity.}
To probe memorization, we give the three backbones only the project identity and CVE ID; Recall@5 reaches 0.46\%--3.56\% within projects and 2.43\%--6.71\% across projects, far below their agent results.
Direct memorization is therefore unlikely to explain most performance, although partial familiarity remains possible.

\textbf{Conclusion validity.}
We use fixed seeds and configurations where supported, but hosted APIs may remain nondeterministic.
Run cost prevented repeated trials and variance estimates, while provider interruptions, restrictions, and model updates may affect replication.

\textbf{External validity.}
\emph{PrismVul} spans varied project sizes and languages but requires linked public reports, repository revisions, and fix chains, with uneven language and CWE-R distributions.
RQ3c covers five projects across languages, so its recovery rates may differ elsewhere.

\section{Related Work}
\label{sec:related-work}

\textbf{General Bug Localization.}
Bug localization uses test executions~\cite{kang2024quantitative, li2019deepfl, li2016iterative} and reports~\cite{saha2013improving, sun2019bug, zhou2012should}, with recent methods applying learned representations, reranking, or LLM-guided repository exploration~\cite{niu2025deep, reddy2025swerank, chen2025locagent, yang2024swe, xia2024agentless, jiang2025cosil}.
These methods address general issues or mix security and other bugs, whereas our study focuses on vulnerabilities.

\textbf{Empirical Vulnerability Studies.}
Empirical studies characterize vulnerabilities in Android and Python software~\cite{linares2017empirical, alfadel2023empirical, quan2025empirical}, while localization approaches trace files or functions from reports, consider patch availability, or combine runtime evidence with code analysis~\cite{sun2024tracing, wu2024effective, zhang2025vfarch, xi2025trace}.
We compare technique families using third-party reports under different project settings and historical references.

\textbf{Vulnerability Benchmarks.}
Large vulnerability datasets support detection~\cite{fan2020ac, zhou2019devign, chen2023diversevul, ding2024vulnerability, chakraborty2021deep}, but label errors and duplication have motivated more carefully curated benchmarks~\cite{croft2022data, ding2024vulnerability, lu2025icvul, li2024cleanvul}.
Unlike these detection datasets, VLoc Bench localizes files from CWE descriptions~\cite{priyanshu2026vulnerability}, while \emph{PrismVul} links third-party reports to vulnerable revisions and function-level ground truth.

\section{Conclusion}
\label{sec:conclusion}

In this paper, we show how historical vulnerability information supports function-level localization from third-party reports. Towards that end, we present \emph{PrismVul}, which links such reports to vulnerable repository revisions and function-level ground truth for 6,851 vulnerability entries across 831 OSS projects and 11 programming languages.
Across four technique families, CoIR and LLM agents outperform statistical and ML methods, with agents leading within and across projects and surpassing the evaluated general bug localization methods.
Historical third-party reports are shown to significantly contribute to the results of both the agentic and CoIR approaches. We additionally show that, for the agentic approaches,
post-fix summaries are a feasible historical data source.
Our analyses also reveal persistent challenges: multi-location vulnerabilities are often only partially localized, relevant files do not guarantee vulnerable functions, and no technique reliably recovers all functions that developers need to modify.
Some missed functions are connected through call relations to functions already identified by agents, suggesting an opportunity for recovery.
\emph{PrismVul} and our findings provide a foundation for future vulnerability localization research.

\section{Data Availability}
\label{sec:data-availability}

The \emph{PrismVul} benchmark and code are available at \url{https://github.com/mingscai/PrismVul}.

\bibliographystyle{IEEEtran}
\bibliography{references}

\end{document}